\documentclass[11pt]{article}

\usepackage[margin=1in]{geometry}
\usepackage{microtype}
\usepackage{amsmath}
\usepackage{amssymb}
\usepackage{amsthm}
\usepackage{stmaryrd} 
\usepackage{graphicx}
\usepackage{xcolor}
\usepackage{booktabs}
\usepackage{array}
\usepackage{hhline}
\usepackage[hyphens]{url}
\usepackage[numbers,sort&compress]{natbib}
\usepackage[
  colorlinks=true,
  linkcolor=blue!60!black,
  citecolor=blue!60!black,
  urlcolor=blue!60!black,
  pdftitle={Quantifier-Free Reasoning over Partially Defined Boolean Functions},
  pdfauthor={Ondrej Huvar, Nikola Benes, Martin Jonas, David Safranek, Samuel Pastva}
]{hyperref}

\newcolumntype{L}[1]{>{\raggedright\let\newline\\\arraybackslash\hspace{0pt}}m{#1}}
\newcolumntype{C}[1]{>{\centering\let\newline\\\arraybackslash\hspace{0pt}}m{#1}}
\newcolumntype{R}[1]{>{\raggedleft\let\newline\\\arraybackslash\hspace{0pt}}m{#1}}

\theoremstyle{plain}
\newtheorem{theorem}{Theorem}
\newtheorem{lemma}[theorem]{Lemma}
\newtheorem*{restatedtheorem}{Theorem}

\theoremstyle{definition}
\newtheorem{definition}{Definition}
\newtheorem{example}{Example}

\newcommand{\bool}{\ensuremath{\mathbb{B}}}
\newcommand{\vars}{\ensuremath{\mathit{Var}}}
\newcommand{\funs}{\ensuremath{\mathcal{F}}}
\newcommand{\subst}[3]{\ensuremath{{#1}[#2 \leftarrow #3]}}
\newcommand{\reg}{R}

\newcommand{\eval}[1]{\ensuremath{\llbracket #1 \rrbracket}}
\newcommand{\vect}[1]{\bar{#1}}
\newcommand{\vectIndex}[2]{\ensuremath{{#1}_{#2}}}

\newcommand{\monP}{\mathit{mon}}
\newcommand{\specP}{\mathit{spec}}
\newcommand{\pairwise}{\mathit{pcon}}
\newcommand{\intersectP}{\mathit{intersect}}
\newcommand{\arity}{\mathit{arity}}
\newcommand{\terms}{\mathit{terms}}

\newcommand{\enforced}{\mathit{e}}
\newcommand{\naiveS}{\psi_\mathit{naive}}
\newcommand{\nomonS}{\psi_\mathit{no\text{-}mon}}

\newcommand{\upS}{\mathit{up}}
\newcommand{\downS}{\mathit{down}}

\newcommand{\extspec}{\mathcal S_\mathsf{ext}}

\newcommand{\tool}[1]{\textsc{#1}}

\newcommand{\Iall}{\mathcal I_\mathit{all}}

\newcommand{\fpos}{f^\mathsf{p}}
\newcommand{\fneg}{f^\mathsf{n}}
\newcommand{\fspec}{f^\mathsf{s}}
\newcommand{\fext}{f^\mathsf{ext\text{-}s}}

\title{Quantifier-Free Reasoning over Partially Defined Boolean Functions}

\author{%
  Ond\v{r}ej Huvar, Nikola Bene\v{s}, Martin Jon\'a\v{s}, David \v{S}afr\'anek,
  Samuel Pastva\thanks{The complete reproducibility artefact (source code and
  input data) is publicly available on Zenodo:
  \url{https://doi.org/10.5281/zenodo.24974247}; see also
  \citep{huvar2026artefact}.}\\[0.6em]
  \normalsize Masaryk University, Brno, Czech Republic%
}

\date{December 2026}

\begin{document}

\maketitle

\begin{abstract}
The inference of Boolean dynamical systems, such as Boolean networks (BNs), is a fundamental problem in computational biology and knowledge representation. In these applications, unknown system components are modeled as partially defined Boolean functions (pdBFs). Rather than exact data points, partial knowledge is often specified symbolically via subspaces (cubes) alongside overarching structural requirements, such as monotonicity. Existing state-of-the-art BN inference tools struggle to balance completeness, expressiveness, and scalability at higher function arities. In this paper, we formalize the synthesis of pdBFs from cube-based specifications. While a~naive formulation requires expensive universal quantification, our primary contribution is a novel quantifier-free instantiation scheme. By introducing at most quadratically many structural lemmas, we reduce the problem to a quantifier-free formulation, further optimized via a lazy, on-the-fly formula construction. We implement our approach using the \tool{Z3} solver and evaluate it on over 4,000 realistic BN inference benchmarks. Our results demonstrate that this instantiation-based encoding dramatically outperforms the naive quantified approach, as well as the state-of-the-art tools \tool{Bonesis} and \tool{Aeon}.
\end{abstract}

\section{Introduction}

Partially defined Boolean functions (pdBFs) represent a longstanding area of research~\cite{ibaraki2011partially}. A pdBF is characterized by a collection of known input-output pairs, leaving all remaining function bits undetermined. The core question concerning pdBFs is finding their \emph{extensions}; that is, fully specified Boolean functions that agree with the prescribed input-output pairs. Extensions that fall into specific classes of Boolean functions (e.g., monotone or non-degenerate extensions~\citep{ibaraki2011partially}) are often of particular interest.

To compactly represent datasets with undetermined inputs (missing bits), pdBFs are naturally formulated using \emph{subspace specifications} (cubes representing subspaces or products of literals for which the function output is prescribed). This representation is widely utilized across logic synthesis~\cite{brayton1990multilevel,scholl1997minimizing,garg2014ice} and exact machine learning~\cite{boros1999logical,ignatiev2021sat}, where functions are often synthesized from lists of cubes, implicants, or decision lists.

Our main motivation in this paper is the application of pdBFs in the \emph{inference} of Boolean dynamical systems (specifically, Boolean networks, or BNs). BNs are prevalent in systems biology as simplified models of gene regulation and other biochemical dynamical processes~\cite{rozum2024boolean}. Here, each network consists of $n$ Boolean functions prescribing the dynamics of $n$ system components. The partial definition of each function comes from a discretization of real-world observations of the underlying biological process~\cite{chevalier2025data}, or from abstract constraints enforcing the presence of certain dynamical features (e.g., at least two distinct steady states). Importantly, rather than providing exact data points, these constraints often yield symbolic, cube-based specifications (e.g., bounding an output within an interval over a subspace). Furthermore, the inferred BN functions must often satisfy monotonicity properties dictated by the underlying biochemical mechanisms.

Beyond biology, BNs and BN inference are applicable in areas such as robotics~\cite{roli2011onthedesign}, psychology~\cite{yang2024modeling}, and multi-agent systems~\cite{colley2022spread}. In reasoning and knowledge representation, BNs are formally equivalent to Abstract Dialectical Frameworks (ADFs)~\cite{heyninck2025abstract}. As such, our results also immediately transfer to ADF \emph{realizability}~\cite{puhrer2020realizability}.

\subsection{Related Work.}

The state-of-the-art solution for Boolean network inference is the tool \tool{Bonesis}~\cite{chevalier2024bonesis}, which encodes the problem into Answer Set Programming (ASP). While this approach enables great scalability, it has two significant limitations. First, the current encoding is limited to monotone Boolean functions; because monotonicity is common but not universal in biological applications, \tool{Bonesis} cannot be directly used to infer BNs that utilize non-monotone functions. Second, \tool{Bonesis} defines each unknown function syntactically through a DNF encoding. This approach is highly tractable for low-arity functions but explodes exponentially with higher arities. To mitigate this, \tool{Bonesis} offers an option to limit the number of DNF cubes in the inferred functions, trading completeness for scalability.

An alternative to \tool{Bonesis} is the tool \tool{RE:IN}~\cite{yordanov2016method}, which encodes the problem within the Satisfiability Modulo Theories (SMT) framework. 
However, for each pdBF, the solutions are limited to a choice from 20 predefined templates that are monotone by design. Furthermore, \tool{RE:IN} only allows reasoning over specific input-output pairs, not subspaces. Similarly, 
\citet{kobayashi2014ilp} propose a complete quantifier-free encoding of function tables into ILP and SMT. However, the method does not involve monotonicity constraints, suffers from the same exponential blowup as \tool{Bonesis}, and is limited to input-output pairs.

\citet{huvar2026smt} demonstrate that SMT with uninterpreted functions and monotonicity constraints can be used for quantifier-free inference by applying the concept of local extensions~\cite{sofronie2007automated}. However, their encoding is also limited to input-output pairs. In contrast, within the Boolean domain, our approach is significantly more expressive, allowing specifications constraining entire symbolic subspaces.

The tool \tool{Aeon}~\cite{benevs2022aeon} solves the problem by encoding candidate functions using Binary Decision Diagrams (BDDs). While this method is complete and supports a wide range of additional extension classes, it suffers from poor scalability, primarily due to high function arities. Other inference methods are based on genetic programming or heuristic search~\cite{puvsnik2022review, sato2021boolean}. These methods typically cannot characterize the complete solution space, nor can they certify that no solution exists.

\subsection{Contribution.}

In this paper, we formalize the problem of reasoning over partially defined Boolean functions described by cube-shaped subspace specifications, with an extension incorporating monotonicity. We demonstrate the practical application of this problem in BN inference. After presenting a~naive encoding of this problem using universal quantification in SMT, our primary contribution is a novel, quantifier-free instantiation scheme. By introducing at most quadratically many additional lemmas (integrity constraints), we reduce the problem to an equisatisfiable, purely quantifier-free formulation. Moreover, we propose a lazy implementation of the approach, which constructs the formula on-the-fly, typically requiring significantly fewer lemmas overall. We implement our approach using the SMT solver \tool{Z3} and evaluate it on over 4,000 realistic Boolean network inference benchmarks. The results show that our approach outperforms both the naive quantified encoding and the BDD-based encoding (\tool{Aeon}), as well as the ASP-based state of the art (\tool{Bonesis}).

\section{Preliminaries}

The set of Booleans is denoted $\bool = \{ 0, 1 \}$. We work with
standard propositional logic with Boolean variables and logical
connectives. Let $\vars$ be a fixed countable set of Boolean variables. Given a
propositional formula $\varphi$ and an assignment
$M \colon \vars \rightarrow \bool$, the formula can be \emph{evaluated} to
$\eval{\varphi}_M \in \bool$ as usual. If $\eval{\varphi}_M = 1$, we call $M$ a
\emph{model} of $\varphi$, which we also write as $M \models \varphi$.
We also work with propositional logic \emph{with uninterpreted Boolean
functions}. Let $\funs$ be a fixed countable set of function symbols, 
where each $f \in \funs$ has an associated arity $\arity(f)$. 
A propositional formula with uninterpreted Boolean
functions is inductively defined as either a Boolean variable, an application of a logical connective to existing
formulas, or a function symbol $f \in \funs$ applied to $\arity(f)$ formulas,
written as $f(\varphi_1, \ldots, \varphi_{\arity(f)})$.  The notions of
\emph{evaluation} and \emph{model} then naturally extend to assignments $M$ that map each $v \in \vars$ to $M(v) \in \bool$, and each $f \in \funs$ to a Boolean function $M(f) \colon \bool^{\arity(f)} \rightarrow \bool$. As the logic is a fragment of the logic of equality and uninterpreted functions (QF\_EUF), its satisfiability can be decided by modern SMT solvers, e.g., \tool{Z3}~\cite{de2008z3}.
As all function symbols stand for Boolean functions, the classical concepts of a formula and term coincide, but we speak about \emph{formulas} when we talk about a property and about \emph{terms} when we want to stress the resulting value. The set of all subterms of a~formula $\varphi$ is denoted by $\terms(\varphi)$.

Although the input of the considered problem is quantifier-free, we also use \emph{quantified} propositional formulas with uninterpreted functions in some auxiliary definitions and in the naive algorithm. The quantifiers over propositional variables have their standard semantics. Note that, as we are interested in \emph{satisfiability}, all free variables of a formula are implicitly considered as existentially quantified.

For a vector $\vect{a} \in \bool^n$, we denote its $i$-th component by~$\vectIndex{a}{i}$; similarly for other kinds of vectors. For a~vector
$\vect{a} \in \bool^n$, element $b \in \bool$, and index $1 \leq i \leq n$, we let $\subst{\vect{a}}{i}{b}$ denote the vector that agrees with $\vect{a}$ on all $j \ne i$, and has the value $b$ at position $i$. When the dimension of the vector is clear from the context, we write $\vect{a}$ instead of, e.g., $\vect{a} \in \bool^{\arity(f)}$.

Throughout the paper, we use the standard ordering on $\bool$, where $0 < 1$. 
A Boolean function $f \colon \bool^n \rightarrow \bool$ is
\emph{positively monotone in its $i$-th argument} if, for all
$\vect{a} \in \bool^n$, it is the case that $f(\subst{\vect{a}}{i}{0}) \leq f(\subst{\vect{a}}{i}{1})$. The function is
\emph{negatively monotone in its $i$-th argument} if,
for all $\vect{a} \in \bool^n$, we have $f(\subst{\vect{a}}{i}{0}) \geq f(\subst{\vect{a}}{i}{1})$. The function is \emph{monotone in
  its $i$-th argument} if it is either positively or negatively monotone in that
argument. Finally, the $i$-th argument of $f$ is \emph{essential} if there exists an $\vect{a} \in \bool^n$ such that $f(\subst{\vect{a}}{i}{0}) \not= f(\subst{\vect{a}}{i}{1})$. Intuitively, positive (resp.\ negative) monotonicity dictates that \emph{increasing} the value of an argument can only increase (resp.\ decrease) the output of $f$. Meanwhile, essentiality dictates that the output of $f$ strictly \emph{depends} on its $i$-th argument.

\section{Problem Definition}

Quantifier-free reasoning over pdBFs encoded as uninterpreted functions with monotonicity constraints has been addressed before~\cite{huvar2026smt}. However, their approach supports only pdBFs with definitions based on concrete input-output combinations, 
while practical applications often require generalization to subspaces (or cubes).
Here, we call such a generalization a
\emph{subspace specification}, which dictates the output of the function $f$ for
\emph{all inputs} in a given subspace. Such an input subspace is specified by $n = \arity(f)$ concrete
Boolean intervals $\vect{X} = ([l_1, h_1], \ldots, [l_n, h_n])$, where $l_i, h_i \in \bool$ and $l_i \leq h_i$. Given a concrete interval $[l,h]$ and an element $a \in \bool$, we use the standard notation $a \in [l,h]$ to denote $l \leq a \leq h$.
We also use $\vect{a} \in \vect{X}$ to denote that $a_i \in [l_i,h_i]$ for all $i$.

More generally, we extend this notion to
\emph{symbolic intervals} and \emph{symbolic subspaces}. A symbolic interval $I$ is defined by a pair of terms $I = [\alpha, \beta]$, and a symbolic subspace $\vect{I}$ is a~vector of such symbolic intervals. The membership operator naturally extends to symbolic intervals and subspaces (e.g., $\gamma \in [\alpha, \beta]$ denoting $\alpha \leq \gamma \leq \beta$). Then, given a fixed assignment $M$, a~symbolic interval evaluates to the concrete interval $\eval{[\alpha, \beta]}_M = [\eval{\alpha}_M, \eval{\beta}_M]$, and a symbolic subspace evaluates to the concrete subspace $\eval{\vect{I}}_M = (\eval{I_1}_M, \ldots, \eval{I_n}_M)$.

\begin{definition}[Subspace Specification]
  \label{def:subspace}
    Let $f \in \funs$ be a~function symbol. A~\emph{subspace
    specification for $f$} is a pair $(\vect{I}, O)$, where $\vect{I}$ is a
    vector of symbolic intervals of length $\arity(f)$, and $O$ is a symbolic interval.
    An assignment $M$ satisfies $(\vect{I}, O)$ for $f$ if for all $\vect{a} \in \eval{\vect{I}}_M$, we have
  $M(f)(\vect{a}) \in \eval{O}_M$.
\end{definition}

\begin{example}
  Consider a function symbol $f$ of arity $2$, and let $(([0,0], [x, y]), [1,1])$ be its subspace specification. A~possible satisfying assignment of this specification is $M$ that sets $M(x) = 0$, $M(y) = 1$, and $M(f)(x_1, x_2)$ is defined as $\neg x_1$.
\end{example}

The following definitions then extend the notion of satisfiability modulo monotonicity specification~\cite{huvar2026smt} with subspace specifications.

\begin{definition}[Partial Function Specification]
  \label{def:monotonicity}
  Let $f \in \funs$ be a~function symbol of arity~$n$. A~\emph{partial function
    specification of $f$} is a triple $(\fpos, \fneg, \fspec)$ where
  $\fpos, \fneg \subseteq \{1, \dots, n\}$ are,
  respectively, the indices of \emph{positively monotone} and \emph{negatively
    monotone} arguments of $f$, with $\fpos \cap \fneg = \emptyset$, and $\fspec$ is a finite set of subspace specifications for~$f$.

An assignment $M$ satisfies the partial function specification
  $(\fpos, \fneg, \fspec)$ if:
  \begin{itemize}
  \item $M(f)$ is positively (resp.\ negatively) monotone in the $i$-th argument for each $i \in \fpos$ (resp.\ $i \in \fneg$), and
  \item $M$ satisfies all the subspace specifications in $\fspec$.
  \end{itemize}

A mapping $\mathcal{S}$ that assigns a partial function specification $\mathcal{S}(f)$ to each $f \in \funs$ is called a \emph{partial function specification of~$\funs$}. Such a specification $\mathcal{S}$ is satisfied by an assignment $M$, written $M \models \mathcal{S}$, if $M$ satisfies $\mathcal{S}(f)$ for each $f \in \funs$.
\end{definition}

\begin{definition}[Satisfiability Modulo Partial Function Specification]
    A formula $\varphi$ is called \emph{satisfiable modulo the partial function specification $\mathcal{S}$} if there is an assignment $M$ such that $M \models \varphi$ and $M \models \mathcal{S}$. Such an $M$ is called a \emph{model of $\varphi$ modulo the partial function specification $\mathcal{S}$}, which we also write as $M \models (\varphi, \mathcal{S})$.
\end{definition}

\section{Applications}

Satisfiability modulo partial function specification is a general framework for reasoning about uninterpreted Boolean functions. The important application domain that we target in this paper is the systems biology problem of \emph{Boolean network inference} from partial steady-state data. 

A~Boolean network (BN) is a~dynamical system consisting of a~finite set of variables $V$. Each variable $v$ is equipped with a~sequence $\reg_v$ of distinct variables from $V$ called the \emph{admissible regulators} of $v$ (the elements of $\reg_v$ are denoted $\reg_v(1)$, \ldots, $\reg_v(k)$) and an \emph{update function} $f_v \colon \bool^{\reg_v} \to \bool$. 
Intuitively, each variable represents the presence or absence of a specific biochemical compound, while its update function represents the mechanistic process through which the compound is produced or degraded~\cite{rozum2024boolean}.
In biological applications, the update functions are typically monotone in some or even all of their arguments.

Key components of BNs are \emph{trap spaces}: partially committed, irreversible states~\cite{klarner2015computing}. Intuitively, trap spaces are subspaces of $\bool^V$ closed under the application of update functions. Formally, a trap space $T$ is a~mapping that assigns a Boolean interval to each variable in $V$,
such that for every update function $f_v$ and input valuation $\sigma \in \bool^{\reg_v}$ that belongs to $T$, we have $f_v(\sigma) \in T(v)$ (where $\sigma \in \bool^{\reg_v}$ belongs to $T$ if $\sigma(r) \in T(r)$ for every $r \in \reg_v$).

The BN inference problem is then to find a concrete BN $B$ such that the update functions of $B$ have the prescribed regulators and monotonicity, and $B$ exhibits the desired set of trap spaces. These trap spaces correspond to available observations of biological partial steady states, such as individual cell types~\cite{chevalier2025data}. 

Due to uncertainty in real-world data, these observations are often partial. Consequently, aside from using intervals $[0,0]$, $[1,1]$, and $[0,1]$ to express ``stable low'', ``stable high'', and ``unstable'' compound activity, observations can also be defined using symbolic intervals $[x, y]$ to express unknown or uncertain activity. These variables $x$ and $y$ can then be subject to additional constraints, e.g., asserting a relative ordering between several uncertain activity levels.

Formally, the inputs of a BN inference problem are:
\begin{itemize}
    \item for each $v \in V$, a sequence $\reg_v$ of its admissible regulators and
    a mapping $m_v \colon \reg_v \to \{ \mathsf{p}, \mathsf{n}, \mathsf{-} \}$ determining the monotonicity of the function arguments (positively monotone, negatively monotone, or no requirement); and
    \item a finite collection of trap space observations $\mathcal T$, each given as a mapping from $V$ to a~symbolic interval.
\end{itemize}

The BN inference problem can be directly expressed as a satisfiability modulo partial function specification problem.
First, let $\funs = \{ f_v \mid v \in V \}$ be a set of uninterpreted function symbols (reusing the notation).
Then, let $\mathcal{S}$ be a partial function specification where $\mathcal{S}(f_v) = (\fpos_v, \fneg_v, \fspec_v)$.
The monotonicity constraints are defined as $\fpos_v = \{ i \mid m_v(\reg_v(i)) = \mathsf{p} \}$ and
$\fneg_v = \{ i \mid m_v(\reg_v(i)) = \mathsf{n} \}$.
The subspace specification is defined as $\fspec_v = \{ (T|_{\reg_v}, T(v)) \mid T \in \mathcal T \}$, where
$T|_{\reg_v}$ is a vector of the symbolic intervals of $T$ that correspond to the regulators of $v$, i.e., $T|_{\reg_v} = (T(\reg_v(1)), \ldots, T(\reg_v(k)))$ with $k = \arity(f_v)$.

It is easy to see that any assignment $M$ for which $M \models \mathcal{S}$ represents a valid solution to the BN inference problem.

\subsection{Additional Constraints.}

In practical applications, the specification $\mathcal{S}$ can be combined with various constraints $\varphi$, and the goal is to discover a model $M$ for which $M \models (\varphi, \mathcal{S})$. Here, we list a few biologically motivated examples that are expressible within our framework.

\emph{Argument essentiality:} In the current formulation, $\reg_v$ describes the possible regulators of $f_v$; however, it is not enforced that $f_v$ actually depends on all of them. For that, we can introduce an essentiality constraint for any $\reg_v(i)$, using a vector of fresh variables $\vect{x}$ of length $\arity(f_v)$:
\[
\mathit{essential}_{v,i} ~:=~ f_v(\subst{\vect{x}}{i}{0}) \not= f_v(\subst{\vect{x}}{i}{1}).
\]

\emph{Trap space completeness:} A complete (or fully percolated~\citep{trinh2025mapping}) trap space is one where the full interval $[0,1]$ is allowed only if the corresponding update function actually admits both output values for suitable states from the trap space. Let $T$ be a~trap space specification mapping each $v \in V$ to the symbolic interval $[\alpha_v, \beta_v]$. The completeness of $T$ can then be expressed as:
\[
\mathit{complete}_T := \bigwedge_{v \in V} \Big( (\alpha_v \not= \beta_v) \rightarrow \big(\vect{x}^v \in T|_{\reg_v} ~\land~ \vect{y}^v \in T|_{\reg_v} ~\land~ f_v(\vect{x}^v) \not= f_v(\vect{y}^v)\big)\Big).
\]
Here, for every $v \in V$, $\vect{x}^v$ and $\vect{y}^v$ are vectors of fresh variables (of length $\arity(f_v)$), whose values are witnesses of both possible results of $f_v$. Recall that $\vect{x} \in T|_{\reg_v}$ abbreviates a~conjunction asserting that each component of $\vect{x}$ falls within the corresponding symbolic interval from $T|_{\reg_v}$.

\emph{Value canalization:} Finally, \emph{canalization}~\cite{kadelka2026canalization} is a common property of biological update functions. Intuitively, canalization states that a value of a certain argument of $f$ completely fixes the output of $f$ (though $f$ can still behave arbitrarily for other input configurations). Here, the canalization of the $i$-th argument in $f$ (when set to $a$) to the output value $b$ is expressed by a specification $(\vect{I}, O)$, such that $I_i = [a,a]$, $I_j = [0,1]$ for every $j \ne i$, and $O = [b,b]$. In other words, the output of $f$ must be~$b$ across the whole subspace that only restricts the $i$-th argument to $a$.

\begin{example}[BN Inference]
Consider an inference problem over two variables, $v$ and $w$. Let $v$ be self-activating ($\reg_v = (v), m_v(v) = \mathsf{p}$), and let $w$ be a downstream target regulated by both variables ($\reg_w = (v, w)$). To allow for potentially non-monotone regulation, we leave the monotonicity of $w$ unconstrained ($m_w(v) = m_w(w) = \mathsf{-}$).

We introduce two trap space observations:
\begin{itemize}
    \item $T = \{ v \mapsto [0,0], w \mapsto [0,0] \}$, representing a fully known stable state where both variables are low, and
    \item $U = \{ v \mapsto [1,1], w \mapsto [0,y] \}$, representing an observation where the activity of $v$ is stable, and the activity of $w$ is uncertain, but its lower bound is fixed at $0$.
\end{itemize}

A possible solution to this problem is $M(f_v)(v) = v$ and $M(f_w)(v, w) = v \ne w$ (i.e., XOR). In this case, all regulators are essential, and $M(f_w)$ is non-monotone. Setting $M(y) = 1$ results in the trap space $U$ being complete due to the unstable $w$.

Meanwhile, $M'(f_v)(v) = v$ and $M'(f_w)(v, w) = v$ is also a valid solution. Here, $w$ is not an essential argument of $M'(f_w)$, but $M'(f_w)$ itself is monotone. Furthermore, setting $M'(y) = 1$ produces a valid trap space, but not a complete one, because $M'(f_w)(1, w) = 1$ for any value of $w$. Notably, both solutions require that $y$ be set to $1$ to satisfy the trap space conditions, but other solutions with $y=0$ do exist.
\end{example}

\section{Algorithm}

Our main contribution is an algorithm that addresses satisfiability modulo partial function specification without relying on universal quantification. We present this method in several steps: First, we introduce a naive solution, encoding the problem into a~formula \emph{with universal quantifiers} (serving as a baseline for subsequent comparisons). 

Then, we study a simplified variant of the problem, considering only subspace specifications (i.e., with $\fpos$ and $\fneg$ empty for all $f$). We show that the framework of local extensions~(i.e., replacing universal sub-formulas by a~conjunction of their instances for each appropriate term~\citep{sofronie2007automated}), which has been previously used to address monotonicity~\cite{huvar2026smt}, cannot be directly applied to subspace specifications.

However, we show that quantifier-free encoding of the problem is possible if the quantifier instantiation is extended with symbolic checking of pairwise consistency of specifications.
In the final step, we then reconcile our new approach with monotonicity by extending the specification to cover all cases that follow from the combination of monotonicity constraints and the original subspace specifications.

For the rest of the section, let us fix a~specific instance of the problem,
i.e., a~concrete quantifier-free formula $\varphi$ using a~finite set of uninterpreted functions $\mathcal F$,
and a partial function specification $\mathcal S$ that assigns to each $f \in \mathcal F$ the triple $\mathcal{S}(f) = (\fpos, \fneg, \fspec)$.
Without loss of generality, we assume that all the intervals across all the subspace specifications are given as pairs of variables
(as any terms or constants can be replaced by fresh variables, whose definition is then added to~$\varphi$).
We use $\Iall$ to denote the set of all these intervals.

\subsection{Quantified Encoding.}

To encode the monotonicity specification $\fpos$ and $\fneg$ succinctly, we first need some auxiliary notation: Let $\bar a$, $\bar b$ be two vectors of length $\arity(f)$. Then, $\bar a \sqsubseteq_f \bar b$ holds if $a_i \le b_i$ for all $i \in \fpos$, $a_i \ge b_i$ for all $i \in \fneg$, and $a_i = b_i$ for all other $i$. We then introduce the formula:
\[
\monP_f(\bar x, \bar y) ~:=~ \bar x \sqsubseteq_f \bar y \rightarrow f(\bar x) \le f(\bar y).
\]
We call $\monP_f(\bar x, \bar y)$ the \emph{monotonicity lemma} for $f$, $\bar x$, and $\bar y$.
Clearly, $f$ satisfies its monotonicity constraints $\fpos$ and $\fneg$ precisely if $\forall \bar x, \bar y.\, \monP_f(\bar x, \bar y)$ holds~\cite{huvar2026smt}.

Now, let $\specP_{f, \bar I, O}(\bar x)$ denote $\bar x \in \bar I \rightarrow f(\bar x) \in O$.
We call $\specP_{f, \bar I, O}(\bar x)$ the \emph{subspace specification lemma}
for $f$, $(\bar I, O)$, and $\bar x$. Clearly,
$M \models \forall \bar x.\, \specP_{f, \bar I, O}(\bar x)$ precisely if $M$ satisfies the
subspace specification $(\bar I, O)$ for $f$.
The naive encoding of the problem is therefore defined as:
\[
\naiveS :=
\varphi \land \bigwedge_{[x,y] \in \Iall} x \le y \land
\bigwedge_{f \in \mathcal F}
\left(
\forall \bar x, \bar y.\, \monP_f(\bar x, \bar y) \land
\bigwedge_{(\bar I, O) \in \fspec}
\forall \bar x.\, \specP_{f, \bar I, O}(\bar x)
\right).
\]
The models of $\naiveS$ then exactly correspond to solutions to the original satisfiability modulo $\mathcal{S}$ problem.

\subsection{Without Monotonicity Constraints}

Let us first assume that there are no monotonicity constraints, i.e., that $\fpos$, $\fneg$ are empty for all $f$. Consequently, all monotonicity lemmas of such a specification are tautologies and can be ignored.

To deal with the remaining universal quantification related to the specification lemmas, we need two ingredients:
we instantiate the corresponding specification lemma for every occurrence of $f$ in~$\varphi$ and, moreover,
we assert that the specifications for every $f$ are pairwise consistent.

\begin{example}\label{ex:pc}
To demonstrate why the pairwise consistency assertion is needed, consider the following specification.
Let $\varphi := (f(0, 1) \ne f(1, 0))$ and let
\begin{align*}
\fspec := \{ & (([0, 1], [0, 0]), [0, 0]), \\
           & (([0, 0], [0, 1]), [1, 1]) \}\text{.}
\end{align*}
This specification is clearly unsatisfiable, as $\fspec$ requires $f(0, 0)$ to be both $0$
and $1$ at the same time.
However, if we only added quantifier instances $\specP_{f,\vect{I},O}(\bar t)$ due to the terms $f(\bar t)$ appearing in $\varphi$,
we would get $f(0, 1) \in [1, 1] \land f(1, 0) \in [0, 0]$ (simplified for brevity), which is satisfiable together with~$\varphi$. Notably, this counterexample shows why subspace specifications are not a local theory extension in the sense of \citet{sofronie2007automated}: instantiating the universal quantifier with all function terms $f(\bar t)$ appearing in the formula $\varphi$ does not give an equisatisfiable result.
\end{example}

To specify the pairwise consistency of the specifications, we need a~predicate that says two intervals have a~non-empty intersection. Assuming that all intervals are non-empty, we can use the following definition:
\[
\intersectP([x_1, y_1], [x_2, y_2]) := (\neg x_1 \land \neg x_2) \lor (y_1 \land y_2).
\]
The pairwise consistency of $\mathcal S$, denoted by $\pairwise(\mathcal S)$, is then asserted by the formula:
\[
\bigwedge_{f \in \mathcal F}
\bigwedge_{\substack{
(\bar I, O) \in \fspec \\
(\bar {I'}, O') \in \fspec}
} \left( \bigwedge_i \intersectP(I_i, I'_i) \right)
\rightarrow \intersectP(O, O').
\]
We call every conjunct of this formula the \emph{pairwise consistency lemma}
for $f$, $(\bar I, O)$, and $(\bar I', O')$.

The quantifier-free encoding of the problem without monotonicity constraints is now defined as:
\[
\nomonS :=
\varphi \land \bigwedge_{[x,y] \in \Iall} x \le y \land \pairwise(\mathcal S) \land
\bigwedge_{f \in \mathcal F}
\bigwedge_{(\bar I, O) \in \fspec}
\bigwedge_{f(\bar t) \in \terms(\varphi)} \specP_{f, \bar I, O}(\bar t).
\]

\begin{theorem}\label{thm:no-mon}
Let $\fpos$, $\fneg$ be empty for all $f$.
Then $\naiveS$ is satisfiable if and only if $\nomonS$ is satisfiable.
\end{theorem}
\begin{proof}[Proof idea]
For the only-if direction, we only need to show that every model of $\naiveS$ satisfies the pairwise-consistency constraints and the specification lemmas, which is trivial.
For the if direction, we take a~model $M$ of $\nomonS$ and provide a~model $M'$ of $\naiveS$ by defining $M'(f) = f'$ as:
\[
f'(\bar a) = \begin{cases}
\eval{f(\bar t)}_M & f(\bar t) \in \terms(\varphi)
\text{ and } \eval{\bar t}_M = \bar a; \\
b & (\bar I, O) \in \fspec, \bar a \in \eval{\bar I}_M, \\
& \text{and } \eval{O}_M = [b, b]; \\
0 & \text{otherwise.}
\end{cases}
\]

Intuitively, observe that $M$ and $M'$ agree on every $f(\bar t) \in \terms(\varphi)$, and that due to $\pairwise(\mathcal{S})$, the function $f'$ is well defined. The proof that $M'$ built this way is indeed a model of $\naiveS$ is provided in \appendixname~\ref{app:proofs}.
\end{proof}

\subsection{With Monotonicity Constraints}

We now focus on the general case.
To deal with both the monotonicity constraints and the subspace specification, we instantiate the monotonicity lemmas for every occurrence of $f$ in $\varphi$~\cite{sofronie2007automated}, but we also need to extend the subspace specification to account for function outputs that follow from function monotonicity.

\begin{example}\label{ex:ext}
To show why the original instantiation scheme is not sufficient even when the specification is pairwise consistent,
consider the following situation.
Let $\varphi := (f(0, 1, 1) \ne f(0, 0, 1))$, let $\fpos := \{ 1, 3 \}$, $\fneg := \{ 2 \}$, and
\begin{align*}
\fspec := \{ & (([1, 1], [0, 0], [0, 0]), [0, 0]), \\
           & (([0, 0], [0, 0], [0, 1]), [1, 1]) \}\text{.}
\end{align*}
This instance is unsatisfiable, as the first subspace specification requires $f(1, 0, 0) = 0$;
then, due to the monotonicity requirement $1 \in \fpos$, we also need $f(0, 0, 0) = 0$,
which conflicts with the second subspace specification.
Notice, however, that $\fspec$ is pairwise consistent.
The instantiation of $\specP_{f,\vect{I},O}(\bar t)$ for every $f(\bar t) \in \terms(\varphi)$ produces only one non-trivial lemma, $f(0, 0, 1) \in [1, 1]$;
the instantiation of $\monP_f(\bar s, \bar t)$ for every $f(\bar s), f(\bar t) \in \terms(\varphi)$ also produces only one non-trivial lemma, $f(0, 1, 1) \le f(0, 0, 1)$
(with other instantiations equivalent to $\mathit{true}$).
However, these two lemmas together with $\varphi$ are satisfiable. Intuitively, we see that by instantiating $\specP_{f,\vect{I},O}(\bar t)$ and $\monP_f(\bar s, \bar t)$, we do not capture the consequences that follow from the interplay of monotonicity and subspace specifications.
\end{example}

To address this gap, we introduce the notion of extended specification. For every symbolic interval $[x, y]$, we use ${[x, y]}^\uparrow$ to denote the symbolic interval $[x, 1]$ and ${[x, y]}^\downarrow$ to denote the symbolic interval $[0, y]$.
We then define $\upS_f(\bar I, O) = (\bar J, O^\uparrow)$, where
$\bar J$ is defined as $J_i = I_i^\uparrow$ for $i \in \fpos$,
as $J_i = I_i^\downarrow$ for $i \in \fneg$, and
$J_i = I_i$ otherwise.
Dually, we define $\downS_f(\bar I, O) = (\bar K, O^\downarrow)$, where
$\bar K$ is defined as $K_i = I_i^\downarrow$ for $i \in \fpos$,
as $K_i = I_i^\uparrow$ for $i \in \fneg$,
and $K_i = I_i$ otherwise.
The extended specification is then defined as:
\begin{align*}
\extspec(f) ~&:=~ (\fpos, \fneg, \fext), \text{ where } \\
\fext ~&:=~ \{ \upS_f(\bar I, O), \downS_f(\bar I, O) \mid (\bar I, O) \in \fspec \}.
\end{align*}

Intuitively, $\extspec$ prescribes everything that was required by~$\mathcal{S}$, but also every constraint that follows from the interplay of monotonicity and subspace specifications.

\begin{example}
Finally, by continuing Example~\ref{ex:ext}, we show that it is also necessary to consider pairwise consistency of $\extspec$ instead of $\mathcal{S}$. Specifically, the $\extspec$ construction gives
\begin{align*}
\fext = \{ & (([1, 1], [0, 0], [0, 1]), [0, 1]), \\
           & (([0, 1], [0, 1], [0, 0]), [0, 0]), \\
           & (([0, 1], [0, 0], [0, 1]), [1, 1]), \\
           & (([0, 0], [0, 1], [0, 1]), [0, 1]) \}\text{.}
\end{align*}
By instantiating the subspace specification lemmas, we now get $f(0, 1, 1) \in [0, 1] \land f(0, 0, 1) \in [1, 1]$, which is equivalent to $f(0, 0, 1) \in [1, 1]$, and the situation is the same as in Example~\ref{ex:ext}.
However, the new specification is not pairwise consistent because of its second and third rows.
\end{example}

Overall, the solution from the previous section is now modified by replacing the original specification $\mathcal{S}$ with the extended specification $\extspec$ everywhere, including the pairwise consistency lemmas, and by adding instances of the monotonicity lemma $\monP_{f}(\bar s, \bar t)$ for every pair of terms $f(\bar s), f(\bar t) \in \terms(\varphi)$.
The resulting formula is:
\begin{align*}
\psi ~:=~
\varphi \land {} &\bigwedge_{[x,y] \in \Iall} x \le y \land \pairwise(\extspec) \land \\
&\bigwedge_{f \in \mathcal F} \Biggl(
\bigwedge_{(\bar I, O) \in \fext}
\bigwedge_{f(\bar t) \in \terms(\varphi)} \specP_{f, \bar I, O}(\bar t) \land
\bigwedge_{f(\bar s), f(\bar t) \in \terms(\varphi)} \monP_f(\bar s, \bar t).
\Biggr)
\end{align*}

\begin{theorem}\label{thm:mon}
$\naiveS$ is satisfiable if and only if $\psi$ is satisfiable.
\end{theorem}
\begin{proof}[Proof idea]
For the only-if direction, we show that the extended specification is satisfied precisely if the original specification is satisfied, assuming the monotonicity
constraints hold.
For the if direction, we first define an auxiliary function
\[\enforced_f(\bar a) = \max \{\eval{f(\bar t)}_M \mid f(\bar t) \in \terms(\varphi) \text{ and } \eval{\bar t}_M \sqsubseteq_f \bar a\}.\]
Here, the maximum of an empty set is taken to be 0. 

We then take a~model $M$ of $\psi$ and provide a~model $M'$ of $\naiveS$ by defining $M'(f) = f'$ defined as follows:
\[
f'(\bar a) = \begin{cases}
b & (\bar I, O) \in \fext, \bar a \in \eval{\bar I}_M, \\
  & \text{and } \eval{O}_M = [b, b]; \\
\enforced_f(\bar a) & \text{otherwise.}
\end{cases}
\]
The formal proof that $M'$ built this way is indeed a model of $\naiveS$ is provided in \appendixname~\ref{app:proofs}.
\end{proof}

\subsection{Lazy Lemma Generation}

If the problem instance is large, the number of lemmas can be very high (quadratic in the number of function terms for monotonicity lemmas and quadratic in the number of subspace specifications for the pairwise-consistency lemmas).
However, similar to~\citet{huvar2026smt}, we observe that not all the lemmas may be necessary to
establish the (un)satisfiability of the problem instance. Thus, in addition
to the \tool{eager} approach (i.e., solving the whole formula~$\psi$), we also propose the following \tool{lazy} approach:

\begin{enumerate}
\item Let $i = 0$. Let $\mathcal L$ be the set of all pairwise consistency lemmas,
all subspace specification lemmas, and all monotonicity lemmas used in the definition of $\psi$ above. Let $\varphi_0 := \varphi \land \bigwedge_{[x, y] \in \Iall} x \le y$.
\item Check the satisfiability of $\varphi_i$. If the formula is UNSAT,
the final result is UNSAT, and the algorithm ends. If the formula is SAT,
consider an arbitrary model $M$ of $\varphi_i$.
\item Check if $M$ satisfies all the lemmas of $\mathcal L$.
If so, the result is SAT and the algorithm ends.
If not, identify all lemmas $\Gamma \subseteq \mathcal{L}$ violated by $M$.
Remove the lemmas from $\mathcal L$ and set $\varphi_{i + 1} :=
\varphi_i \land \bigwedge \Gamma$. Increase $i$ by one and go to step 2.
\end{enumerate}

In cases where the number of subspace specifications is much greater than the number of function terms appearing in $\varphi$, the number of pairwise-consistency lemmas is much higher than the other kinds of lemmas combined.
This is usually the case for our intended application, i.e., BN inference.
To reduce the number of necessary pairwise-consistency lemmas, we suggest the following two heuristics.

The first heuristic is a ``tiered'' approach in which we first consider only monotonicity
and subspace specification lemmas in step 3, and only once all of these
are satisfied, we look at the pairwise consistency lemmas. This helps in two ways: first, the number of lemmas checked for satisfaction in the early steps is much smaller, and second, once all the monotonicity lemmas and subspace lemmas are satisfied, the resulting model has the potential to satisfy a~large portion of the consistency lemmas.

The second heuristic can be performed whenever the SMT solver offers the option to modify the branching heuristic of the internal SAT solver, namely, to set which variable polarity is tried first during a CDCL decision.  
This allows us to prefer values $M(x) = 0$ and $M(y) = 1$ for symbolic intervals of the form $[x, y]$, where $x$ and $y$ are variables, whenever said interval appears as an output in a~subspace specification.
Consequently, the consistency lemmas are more likely to be satisfied by the returned model, as $\eval{O}_M = [0, 1]$ is consistent with all other specifications.
This potentially leads to a~large decrease in the lazily added pairwise-consistency lemmas.

\section{Experimental Evaluation}

Finally, we demonstrate the practical utility of our method by applying it to realistic problems from the BN inference domain. We implement our method as an extension of the open-source Rust library developed by~\citet{huvar2026smt}, extending it with new assertion types for subspace specifications. These are combined with monotonicity constraints to construct the necessary lemmas that are then passed on to the \tool{Z3} SMT solver~\citep{de2008z3}.
The complete implementation, together with all scripts and input data required to reproduce our experiments, is publicly available on Zenodo~\citep{huvar2026artefact}.
As noted, we implement additional optimizations that further improve the effectiveness of our approach. These heuristics are described and compared in \appendixname~\ref{app:heuristics}. Here, we only consider the naive quantified variant (\tool{smt-quantified}) and the lazy instantiation-based algorithm with all relevant heuristics applied (\tool{smt-instantiated}). Next, we provide a brief overview of the tested benchmark problems and methodology, with additional details available in \appendixname~\ref{app:benchmarks}.

\subsection{Benchmark Problems and Methodology}

The evaluation was performed on two datasets. The first dataset is based on the 285 published BNs from the BBM repository~\cite{pastva2023repository}. Here, to simulate a realistic inference problem scenario, we chose 16 unique but random valuations of input nodes for each model, yielding 3,244 BNs. We then computed all complete trap spaces of each BN and constructed up to 13 distinct specifications, considering $2^k$ randomly chosen complete trap spaces, with $k \in [4,16]$. This yielded 4,482 benchmark instances. If a BN has fewer than 16 input combinations or fewer than $2^{16}$ complete trap spaces, we only generate benchmark instances up to the maximum available amount. All benchmarks in this group are satisfiable by design, covering a wide range of network topologies and complex specifications (up to $2^{16}$ symbolic subspaces per function). As a second benchmark group, we prepared a large gene regulatory network based on the Omnipath database~\cite{omnipath} and coupled it with randomized subsets of partial binarized data from the scRNA-seq prenatal cortex development atlas~\cite{DiBella2021}. This dataset covers 144 benchmark instances and demonstrates scalability on large problem instances (300+ variables) with high function arities (over 70 for some genes).

We executed up to 18 benchmarks in parallel on a 32-core machine with 256GB of RAM. Each benchmark was executed with a 10-minute timeout. 
We consider the ASP-based \tool{Bonesis}~\cite{chevalier2024bonesis}, configured with 8- and 16-cube encodings, as well as the default full encoding. 
We also tested \tool{Bonesis} with a 4-cube encoding, but excluded it because it failed to identify valid solutions on some BBM benchmarks.
Apart from \tool{Bonesis}, we also consider BDD-based \tool{Aeon}. Notably, the BDD-based approach in \tool{Aeon} always computes the full solution set of candidate models. Consequently, its performance is worse than that of \tool{Bonesis}, but it still represents an interesting point of comparison due to its dramatically different approach.

\subsection{Results}

\begin{table}	
	\centering
	\begin{tabular} { L{132pt} R{42pt} R{42pt} R{42pt} R{42pt} }
        \toprule
		{} & \multicolumn{2}{c}{\textsc{BBM}} & \multicolumn{2}{c}{\textsc{Omnipath}} \\
        \midrule
		{Total instances} & \multicolumn{2}{c}{4482} & \multicolumn{2}{c}{144}\\
        & Solved & PAR-2 & Solved & PAR-2 \\
        \midrule
		\tool{smt-instantiated} & 4221 & 80s & 144 & 2s \\
		\tool{smt-quantified} & 3254 & 343s & 87 & 475s \\
		\tool{Bonesis} (default) & 3486 & 280s & 0 & 1200s \\
		\tool{Bonesis} (16 cubes) & 4019 & 146s & 0 & 1200s \\
		\tool{Bonesis} (8 cubes) & 4104 & 117s & 131 & 376s \\
		\tool{Aeon} & 2290 & 594s & 0 & 1200s\\
        \bottomrule
	\end{tabular}
    \caption{The number of successfully solved benchmark instances across the tested methods and the respective PAR-2 score (penalized average runtime with a 10-minute timeout).}	
    \label{tbl:completed-benchmarks}
\end{table}

\begin{figure}
    \centering
    \includegraphics[width=0.75\linewidth]{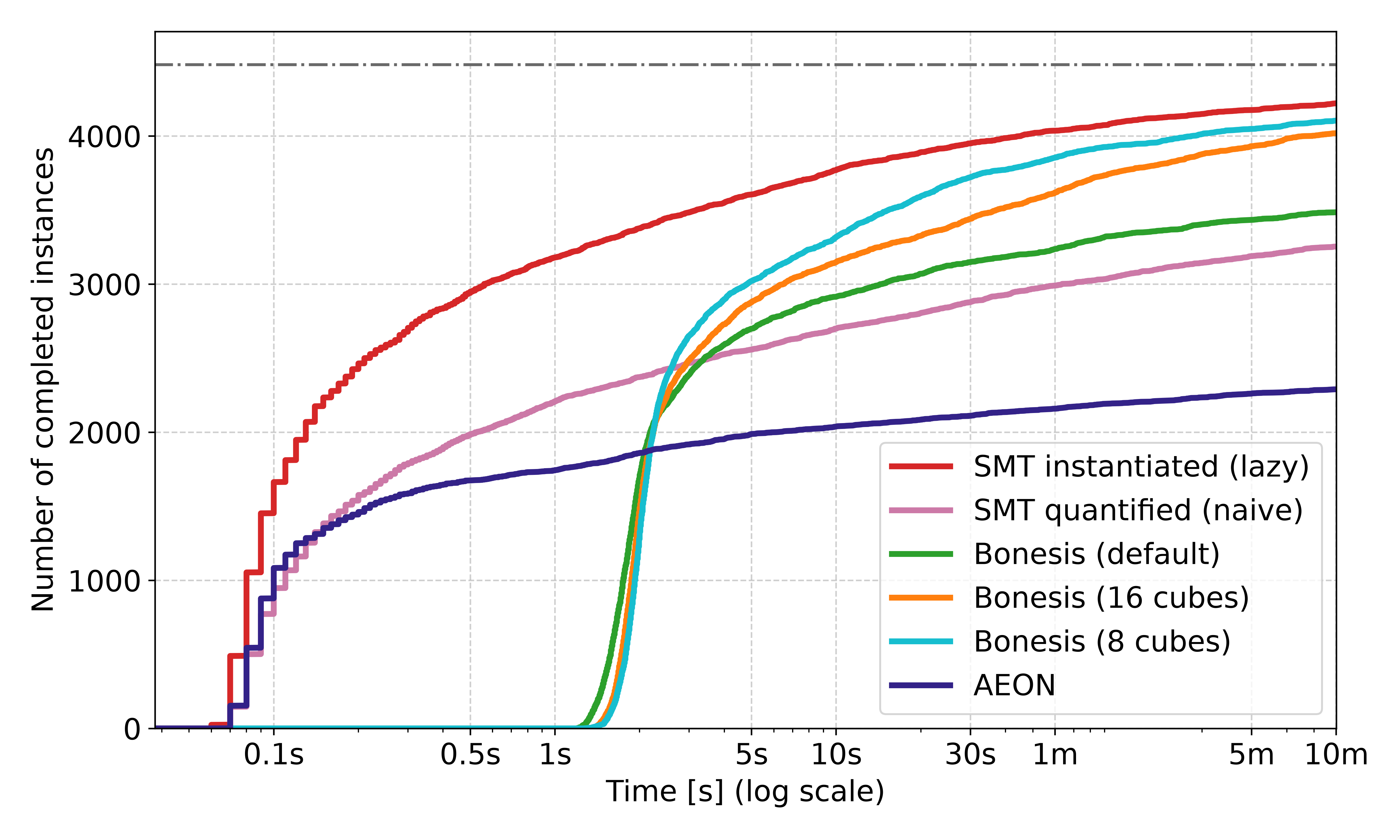}
    \caption{
    A~cumulative plot comparing the performance of the tested methods. The plot shows the number of solved BBM benchmark instances by each method (y-axis) before a~specific time limit (x-axis). The time axis is logarithmic.}
    \label{fig:bbm-results}
\end{figure}

The performance of each method is summarized in Table~\ref{tbl:completed-benchmarks} and Figure~\ref{fig:bbm-results}.
The \tool{smt-instantiated} solved the most BBM benchmark instances (94.1\%), closely followed by \tool{Bonesis} with 8-cube encoding (91.5\%) and 16-cube encoding (89.6\%).
The default \tool{Bonesis} with full DNF encoding and \tool{smt-quantified} solved 77.7\% and 72.6\% of the instances, respectively.
Finally, \tool{Aeon} solved the fewest instances (51.0\%).
One of the main bottlenecks proved to be the number of trap spaces in the specification. However, our \tool{smt-instantiated} approach still managed to solve 75 out of the 185 largest BBM instances with more than $2^{13}$ trap spaces, while \tool{Aeon} solved 55, \tool{smt-quantified} solved just 2, and \tool{Bonesis} could not solve any of them (regardless of configuration).
The main bottleneck of \tool{Aeon} proved to be function arity, as it was unable to solve any benchmark involving function arity greater than 5.
To a lesser degree, the high arity also proved a bottleneck for the \tool{smt-quantified} and the full-encoding \tool{Bonesis} (but not for its restricted variants). 
Out of the 440 instances involving function arity higher than 10, the full-encoding \tool{Bonesis} solved 0, \tool{smt-quantified} solved 7, restricted \tool{Bonesis} variants solved 289 (16-cube encoding) and 323 (8-cube encoding), and \tool{smt-instantiated} solved 312.

Our \tool{smt-instantiated} approach dominated on the Omnipath benchmarks, solving all 144 instances, each under 10 seconds. The \tool{smt-quantified} approach solved all 87 unsatisfiable instances (each under 11 seconds), but could not solve any satisfiable instance within the 10-minute time limit.
Both \tool{Aeon} and the default variant of \tool{Bonesis} failed to solve any Omnipath instance, triggering internal errors during the encoding stage due to the high function arity.
\tool{Bonesis} with 16-cube encoding also did not solve any benchmark in the allotted time.
However, \tool{Bonesis} with 8-cube encoding managed to solve most of the instances within the 10-minute timeout, though it required significantly more time.

\section{Conclusions}

Reasoning over partially defined Boolean functions enables many tasks in logic synthesis, exact machine learning, and systems biology. In this paper, motivated by the problem of Boolean network inference from uncertain biological observations, we generalize this reasoning problem to partial specifications over symbolic intervals combined with monotonicity constraints. As we demonstrate, this problem does not fit within the existing quantifier-free local extensions framework of \citet{sofronie2007automated} and requires a~dedicated solution. We develop a novel instantiation scheme to address this methodological gap, together with a~set of heuristics that improve the performance of our solution. We show that this approach significantly outperforms a naive quantified SMT encoding and the BDD-based tool \tool{Aeon}, and is competitive with the state-of-the-art tool \tool{Bonesis} without sacrificing completeness or expressiveness. As future work, we aim to explore additional universal properties from systems biology, such as the existence of a~\emph{minimal} trap space or the containment of \emph{all} minimal trap spaces within a~prescribed subspace.


\bibliographystyle{plainnat-doi}
\bibliography{aaai2027}


\appendix

\section{Proof Details}
\label{app:proofs}

Before we prove the theorems stated in the main text, we briefly recall the constructions used in the algorithm.
The monotonicity lemma for $\bar x$, $\bar y$ is
\[
\monP_f(\bar x, \bar y)
	:= \bar x \sqsubseteq_f \bar y \rightarrow f(\bar x) \le f(\bar y).
\]
The subspace specification lemma for $\bar x$ is
\[
\specP_{f, \bar I, O}(\bar x)
	:= \bar x \in \bar I \rightarrow f(\bar x) \in O.
\]
The pairwise consistency of $\mathcal S$ is
\[
\pairwise(\mathcal S)
	:= \bigwedge_{f \in \mathcal F}
	\bigwedge_{\substack{
		(\bar I, O) \in \fspec \\
		(\bar {I'}, O') \in \fspec}
	} \left( \bigwedge_i \intersectP(I_i, I'_i) \right)
	\rightarrow \intersectP(O, O'),
\]
where $\mathcal S(f) = (\fpos, \fneg, \fspec)$ and
\[
\intersectP([x_1, y_1], [x_2, y_2])
	:= (\neg x_1 \land \neg x_2) \lor (y_1 \land y_2).
\]

The naive encoding of the problem $\naiveS$ is defined as
\[
\varphi \land \bigwedge_{[x,y] \in \Iall} x \le y \land
\bigwedge_{f \in \mathcal F}
\left(
\forall \bar x, \bar y.\, \monP_f(\bar x, \bar y) \land
\bigwedge_{(\bar I, O) \in \fspec}
\forall \bar x.\, \specP_{f, \bar I, O}(\bar x)
\right).
\]

The quantifier-free encoding without monotonicity $\nomonS$ is defined as
\[
\varphi \land \bigwedge_{[x,y] \in \Iall} x \le y \land \pairwise(\mathcal S) \land
\bigwedge_{f \in \mathcal F}
\bigwedge_{(\bar I, O) \in \fspec}
\bigwedge_{f(\bar t) \in \terms(\varphi)} \specP_{f, \bar I, O}(\bar t).
\]

The extended specification is defined as $\extspec(f) := (\fpos, \fneg, \fext)$,
where
\begin{align*}
\fext &:= \{ \upS_f(\bar I, O), \downS_f(\bar I, O) \mid (\bar I, O) \in \fspec \}, \\
\upS_f(\bar I, O) &:= (\bar J, O^\uparrow), \\
\downS_f(\bar I, O) &:= (\bar K, O^\downarrow), \\
J_i &:= \begin{cases}
		I_i^\uparrow &\text{if } i \in \fpos, \\
		I_i^\downarrow &\text{if } i \in \fneg, \\
		I_i &\text{otherwise},
	\end{cases}\\
K_i &:= \begin{cases}
		I_i^\downarrow &\text{if } i \in \fpos, \\
		I_i^\uparrow &\text{if } i \in \fneg, \\
		I_i &\text{otherwise}.
	\end{cases}
\end{align*}

And finally, the quantifier-free encoding with monotonicity $\psi$ is defined as
\begin{multline*}
\varphi \land {} \bigwedge_{[x,y] \in \Iall} x \le y \land \pairwise(\extspec) \land \phantom{x} \\
\bigwedge_{f \in \mathcal F} \Biggl(
\bigwedge_{(\bar I, O) \in \fext}
\bigwedge_{f(\bar t) \in \terms(\varphi)} \specP_{f, \bar I, O}(\bar t) \land
\bigwedge_{f(\bar s), f(\bar t) \in \terms(\varphi)} \monP_f(\bar s, \bar t)
\Biggr).
\end{multline*}

We now restate the two correctness theorems and prove them in full.

\begin{restatedtheorem}[Restatement of Theorem~\ref{thm:no-mon}]
Let $\fpos$, $\fneg$ be empty for all $f$.
Then $\naiveS$ is satisfiable if and only if $\nomonS$ is satisfiable.
\end{restatedtheorem}

\begin{proof}
For the only-if direction, we show that every model of $\naiveS$ satisfies the pairwise-consistency constraints and the subspace specification lemmas.
However, both these claims are trivial: we know that the model satisfies all the subspace specifications for all input vectors, thus it also satisfies the subspace specification instances and all the subspace specifications have to be consistent.

For the if direction, let us take a model $M$ of $\nomonS$.
We build a model $M'$ of $\naiveS$ as follows:
For every Boolean variable $v$, $M'(v) = M(v)$.
For every function symbol $f$, $M'(f) = f'$, where $f'$ is defined as:
\[
f'(\bar a) = \begin{cases}
\eval{f(\bar t)}_M & f(\bar t) \in \terms(\varphi)
\text{ and } \eval{\bar t}_M = \bar a; \\
b & (\bar I, O) \in \fspec, \bar a \in \eval{\bar I}_M, \\
& \text{and } \eval{O}_M = [b, b]; \\
0 & \text{otherwise.}
\end{cases}
\]

We first need to show that the definition is correct, i.e., that the overlapping cases yield the same result.
Let $f(\bar t) \in \terms(\varphi)$ and let $\eval{\bar t}_M = \bar a$.
Assume that there is a~subspace specification $(\bar I, O) \in \fspec$ such that $\bar a \in \eval{I}_M$.
Because $M$ satisfies $\specP_{f, \bar I, O}(\bar t)$, we know that $\eval{f(\bar t)}_M \in \eval{O}_M$.
Therefore, if $\eval{O}_M = [b, b]$, we know that $\eval{f(\bar t)}_M = b$.
Let us now assume that there are two subspace specifications $(\bar I, O)$ and $(\bar{I'}, O')$ in $\fspec$ such that $\bar a \in \eval{\bar I}_M$ and
$\bar a \in \eval{\bar I'}_M$.
If $\eval{O}_M = [b, b]$ and $\eval{O'}_M = [b', b']$, then due to the pairwise consistency constraint $\pairwise(\mathcal S)$, $b = b'$.

We now show that $M'$ is indeed a~model of $\naiveS$. To do that, we only need to show the satisfaction of
$\forall \bar x .\, \specP_{f, \bar I, O}(\bar x)$ for every subspace specification $(\bar I, O) \in \fspec$.
(Clearly, $M'$ satisfies $\varphi$ as $\eval{f(\bar t)}_{M'} = \eval{f(\bar t)}_M$ for every $f(\bar t) \in \terms(\varphi)$.)
Take an arbitrary $f \in \mathcal F$ and $(\bar I, O) \in \fspec$.
As we know all intervals are nonempty, we only have three options for $\eval{O}_M$: $[0, 1]$, $[0, 0]$, and $[1, 1]$.
In the first case, the constraint is satisfied trivially. In the remaining cases, the satisfaction follows directly from the definition of $f'$ above.
\end{proof}

To prove the second theorem, we first need to prove the following lemma showing that the original subspace specifications and the extended subspace specifications are equivalent, provided that the monotonicity constraints are satisfied.

\begin{lemma}\label{lemma:extspec}
Let $f \in \mathcal F$ and let $M$ be a~model satisfying
$\forall \bar x, \bar y.\, \monP_f(\bar x, \bar y)$.
Then $M$ satisfies \[\bigwedge_{(\bar I, O) \in \fspec} \forall \bar x.\, \specP_{f, \bar I, O}(\bar x)\]
if and only if it satisfies \[\bigwedge_{(\bar I, O) \in \fext} \forall \bar x.\, \specP_{f, \bar I, O}(\bar x).\]
\end{lemma}
\begin{proof}
Let $M$ first satisfy the original specification, let $(\bar I, O) \in \fext$ be arbitrary, and let $\bar a$ be an arbitrary vector of Booleans of the appropriate dimension satisfying $\bar a \in \eval{\bar I}_M$.
If $\eval{O}_M = [0, 1]$, the situation is trivial; let us thus further assume that $\eval{O}_M = [b, b]$ for some Boolean $b$.
There are two ways the extended specification $(\bar I, O)$ might have been constructed.
First, let us assume that there is $(\bar J, Q) \in \fspec$ such that $(\bar I, O) = \upS_f(\bar J, Q)$.
This means that $b = 1$ (as $O = Q^\uparrow$).
We build a~vector $\bar{a'}$ as follows:
For every $i \in \fpos$, we assign to $a'_i$ the lower bound of $\eval{I_i}_M$ (which coincides with the lower bound of $\eval{J_i}_M$ as $I_i = J_i^\uparrow$).
For every $i \in \fneg$, we assign to $a'_i$ the upper bound of $\eval{I_i}_M$ (which coincides with the upper bound of $\eval{J_i}_M$ as $I_i = J_i^\downarrow$).
For the remaining $i$, we set $a'_i := a_i$.
Clearly, $\bar{a'} \sqsubseteq_f \bar{a}$ and $M(f)(\bar{a'}) = 1$. Due to the monotonicity constraint thus also $M(f)(\bar a) = 1$.
The second situation, i.e.~when $(\bar I, O) = \downS_f(\bar J, Q)$ is completely symmetric.

Let now $M$ satisfy the extended specification, let $(\bar I, O) \in \fspec$ be arbitrary, and let $\bar a$ be an arbitrary vector of Booleans of the appropriate dimension satisfying $\bar a \in \eval{I}_M$.
Clearly both $M(f)(\bar a) \in \eval{O^\uparrow}_M$ and $M(f)(\bar a) \in \eval{O^\downarrow}_M$.
However, $\eval{O}_M = \eval{O^\uparrow}_M \cap \eval{O^\downarrow}_M$ and thus $M(f)(\bar a) \in \eval{O}_M$.
\end{proof}

\begin{restatedtheorem}[Restatement of Theorem~\ref{thm:mon}]
$\naiveS$ is satisfiable if and only if $\psi$ is satisfiable.
\end{restatedtheorem}

\begin{proof}
The only if direction of the theorem follows from Lemma~\ref{lemma:extspec}, the argument in the proof of Theorem~\ref{thm:no-mon} for the pairwise consistency, and the fact that all subspace specification lemmas and monotonicity lemmas in $\psi$ are specific instances of quantifiers in $\naiveS$.

For the if direction, let us again take a model $M$ of $\psi$ and build a~model $M'$ of $\naiveS$ as follows:
For every Boolean variable $v$, $M'(v) = M(v)$.
For every function symbol $f$, $M'(f) = f'$, where $f'$ is defined as:
\[
f'(\bar a) = \begin{cases}
b & (\bar I, O) \in \fext, \bar a \in \eval{\bar I}_M, \\
  & \text{and } \eval{O}_M = [b, b]; \\
\enforced_f(\bar a) & \text{otherwise;}
\end{cases}
\]
where
\[\enforced_f(\bar a) = \max \{\eval{f(\bar t)}_M \mid f(\bar t) \in \terms(\varphi) \text{ and } \eval{\bar t}_M \sqsubseteq_f \bar a\}\]
and maximum over an empty set is $0$.

We first need to show that the definition is correct, i.e.~that whenever the first line of the definition can be realized in more than one way, all the realizations give the same result. This again follows from the pairwise consistency requirement $\pairwise(\extspec)$ as in the proof of Theorem~\ref{thm:no-mon}.

We now show that $M'$ is indeed a~model of $\naiveS$.
To do that, we need to show the satisfaction of $\varphi$, the satisfaction of
$\forall \bar x .\, \specP_{f, \bar I, O}(\bar x)$ for every specification $(\bar I, O) \in \fspec$,
and the satisfaction of the monotonicity constraints.

The second part is straightforward:
Take an arbitrary $(\bar I, O) \in \fspec$ and an arbitrary vector $\bar a$ of the appropriate dimensions.
As we know all intervals are nonempty, we again only have three options for $\eval{O}_M$: $[0, 1]$, $[0, 0]$, and $[1, 1]$.
In the first case, the constraint is satisfied trivially. In the remaining cases, the satisfaction follows from the definition of $f'$ and Lemma~\ref{lemma:extspec}.

We now focus on the satisfaction of $\varphi$.
We show that $\eval{f(\bar t)}_{M'} = \eval{f(\bar t)}_M$ for every $f(\bar t) \in \terms(\varphi)$. Let $\bar a = \eval{\bar t}_M$.
There are two possibilities.
First, assume there is a specification $(\bar I, O) \in \fext$ such that $\bar a \in \eval{I}_M$ and $\eval{O}_M = [b, b]$.
Because $M$ satisfies $\specP_{f, \bar I, O}(\bar t)$, we know that then $\eval{f(\bar t)}_M = b = \eval{f(\bar t)}_{M'}$.
Second, let us assume that no such specification exists.
Then $\eval{f(\bar t)}_{M'} = \max \{\eval{f(\bar s)}_M \mid f(\bar s) \in \terms(\varphi) \text{ and } \eval{\bar s}_M \sqsubseteq_f \eval{\bar t}_M\}$.
Because the monotonicity constraints hold for every pair $f(\bar s)$, $f(\bar t) \in \terms(\varphi)$, we know that for every $\eval{\bar s}_M \sqsubseteq_f \eval{\bar t}_M$, $\eval{f(\bar s)}_M \le \eval{f(\bar t)}_M$.
Thus the maximum is realized in $\eval{f(\bar t)}_M$ and $\eval{f(\bar t)}_{M'} = \eval{f(\bar t)}_M$ follows.

Finally, we consider the monotonicity constraints.
Let $f \in \mathcal F$ be arbitrary, and let $\bar a$, $\bar c$ be two vectors of the appropriate dimensions such that $\bar a \sqsubseteq_f \bar c$.
We need to show that $f'(\bar a) \le f'(\bar c)$. There are three possibilities with respect to which line of the definition has been used for $f'(\bar a)$ and $f'(\bar c)$.

In the first case, let us assume that there is $(\bar I, O) \in \fext$ such that
$\bar a \in \eval{\bar I}_M$ and that $\eval{O}_M = [b, b]$.
If $b = 0$, we are done, because $0 \le f'(\bar c)$ holds trivially.
Assume thus that $b = 1$.
Note that this means that $(\bar I, O) = \upS_f(\bar J, Q)$ for some $(\bar J, Q)$ in the original subspace specification set $\fspec$.
From the fact that $\bar a \sqsubseteq_f \bar c$, we also know that $\bar c \in \eval{\bar I}_M$.
Thus $f'(\bar c) = 1$ due to the definition of $f'$.

The case where there is $(\bar I, O) \in \fext$ such that
$\bar c \in \eval{\bar I}_M$ and that $\eval{O}_M = [b, b]$ is completely symmetric.
We only need to examine the case when $b = 0$.
This means that $(\bar I, O) = \downS_f(\bar J, Q)$ and by reasoning dual to the above, we conclude that $f'(\bar a) = 0$.

The last case is the one where both $f'(\bar a)$ and $f'(\bar c)$ have been defined using the auxiliary function $e_f$.
The relation $\sqsubseteq_f$ is clearly transitive and thus whenever $\eval{\bar t}_M \sqsubseteq_f \bar a$, then also $\eval{\bar t}_M \sqsubseteq_f \bar c$. It now follows that $e_f(\bar a) \le e_f(\bar c)$,
because $\max{A} \leq \max{B}$ whenever $A \subseteq B$ (thanks to the definition $\max \emptyset = 0$).
\end{proof}

\section{Optimization Heuristics}
\label{app:heuristics}

The number of additional lemmas required by our approach is quadratic in the size of the input. While effective, this quadratic growth makes the approach challenging to scale for large problem instances with many function terms or subspace specifications. Consequently, we consider two heuristic optimizations aimed at reducing the number of lemmas processed by the solver. Before introducing these optimizations, we recall that our approach uses the following constraints as a substitute for universal quantification:

\begin{itemize}
    \item \emph{interval non-emptiness lemmas}, ensuring each interval is well-formed;
    \item \emph{monotonicity lemmas}, ensuring each pair of function terms follows the prescribed monotonicity;
    \item \emph{subspace specification lemmas}, ensuring the output of each function complies with the prescribed partial specification;
    \item \emph{consistency lemmas}, ensuring there is no pair of conflicting subspace specifications. 
\end{itemize}

\subsection{Lazy Lemma Creation}

The first approach is a relatively standard optimization technique in the field of automated reasoning. Instead of introducing all required lemmas into the formula at once, we invoke the solver incrementally, only introducing lemmas that are violated by the current solution candidate. More formally, the algorithm operates as follows: first, the initial formula $\varphi$ is eagerly extended with all interval non-emptiness lemmas. Then, the remaining lemmas are introduced using the following loop:

\begin{enumerate}
    \item Check the satisfiability of $\varphi$. If the formula is UNSAT, the final result is UNSAT. If the formula is SAT, extract a model $\mathcal{M}$ of $\varphi$.
    \item Check if $\mathcal{M}$ satisfies (a) the prescribed monotonicity, (b) the subspace specifications, and (c) the consistency of the subspace specifications. If yes, $\mathcal{M}$ is a solution. If not, identify lemmas $\psi_1, \ldots, \psi_k$ violated by $\mathcal{M}$.
    \item Set $\varphi \gets \varphi \land \bigwedge_{i=1}^k \psi_i$. Repeat from step (1).
\end{enumerate}

In this appendix, we refer to the basic approach that introduces all lemmas immediately as \tool{eager}, while the incremental algorithm described above is termed \tool{lazy}.

\paragraph{Deferred Consistency Approach.}

Next, we propose an additional optimization to the \tool{lazy} algorithm based on the following observation: the most numerous category of lemmas is typically the consistency lemmas, as their count grows quadratically with the number of subspace specifications. To mitigate this, we propose modifying step (2) of the \tool{lazy} algorithm as follows:

\begin{enumerate}
    \item[2.] For each $f \in \funs$, check if $\mathcal{M}$ satisfies the prescribed monotonicity and subspace specifications. If not, identify the violated lemmas $\psi_1, \ldots, \psi_k$ and proceed to step (3). Otherwise, check the consistency of the subspace specifications. If not satisfied, identify the violated consistency lemmas and use them in step (3).
\end{enumerate}

The rationale behind this change is simple: when a function satisfies the required monotonicity and subspace specifications, the subspace specifications are often already consistent. Meanwhile, in the initial iterations of the standard \tool{lazy} loop, a wide range of inconsistent specifications may be explored simply because the relevant subspace specification lemmas are not yet present in the formula. Consistency lemmas for such spurious solutions are introduced but ultimately become unnecessary in future iterations, where additional subspace specification lemmas force the solver toward a completely different solution. Consequently, we hypothesize that deferring consistency lemmas will reduce overall solving time. We term this approach \emph{lazy lemma creation with deferred consistency}, or \tool{lazy-deferred} for short.

\subsection{Bias Towards Full Intervals}

Each subspace specification $(\overline{I}, O)$ prescribes a symbolic output interval $O = [a,b]$. We observe that setting $[a,b]$ to the full interval (i.e., $[0,1]$) trivially satisfies the subspace specification, eliminating the need for related specification and consistency lemmas. Naturally, this choice may not always be possible due to other constraints. However, our hypothesis is that greedily prioritizing the full interval $[0,1]$ for output intervals $[a,b]$ should result in solutions that require fewer additional lemmas and are thus found faster.

To implement this prioritization, we rely on the fact that the Z3 solver allows setting an initial value for any variable, as well as specifying a \emph{user propagator} to select which value should be explored first when branching on a variable.\footnote{User propagators can also be used for many different applications; here, we only utilize this option to guide relevant decisions toward the desired branch.} We use this mechanism to guide the solver toward a full $[0,1]$ interval whenever that interval appears as an output in a subspace specification. It should be noted that this does not guarantee a formally maximal or minimal solution in terms of the affected variables; it acts only as a heuristic bias toward the specified values. Therefore, we term this approach \tool{biased}, which can be applied across our different algorithm variants (e.g., \tool{eager-biased}, \tool{lazy-biased}, and \tool{lazy-deferred-biased}).

\section{Benchmark Datasets and Methodology}
\label{app:benchmarks}

\paragraph{Biodivine Boolean Models.}

We consider all 285 Boolean networks present in the Biodivine Boolean Models dataset.\footnote{\url{https://github.com/sybila/biodivine-boolean-models}} To simulate different biological conditions, we consider 16 random valuations of input nodes for each BN (for BNs with fewer input valuations, we simply consider all options), yielding 3,244 concrete BNs. Then, we filter out models where input value propagation eliminates all network nodes, as these models are too simple and do not contain any non-trivial complete trap spaces. This filtering step results in 1,965 BNs. Finally, for each BN, we compute its complete trap spaces using \tool{Aeon}, and then generate up to 13 benchmark specification instances using $2^k$ randomly sampled trap spaces, with $k \in \{4, \dots, 16\}$. If the BN has fewer than $2^{16}$ complete trap spaces, we only generate a relevant subset of the benchmarks, with the largest benchmark covering all available trap spaces. This yielded 4,482 benchmark instances.

To build the actual specification, we take each trap space and turn it into a subspace specification that respects the fixed values of each network variable while leaving the remaining variables as symbolic intervals using fresh propositional variables (these can be set to $[0,0]$, $[1,1]$, or $[0,1]$ by the solver). The essentiality and monotonicity of the function arguments are based on the original Boolean network. We do not enforce that the trap space needs to be complete, as this setting is not available in \tool{Bonesis}, which would make the benchmark results incomparable. We also observe that directly \emph{requiring} the network variables that are free in the original trap spaces to be $[0,1]$ (i.e., enforcing full intervals where the original subspace also has a full interval) substantially improves the performance of our \tool{smt} method, but is also something that cannot be enforced in \tool{Bonesis}, and thus we do not use it in our comparisons.

These benchmarks consider a wide range of network topologies and combinations of monotonicity properties. Furthermore, these benchmarks are also satisfiable by construction: one valid solution is always the original Boolean network. A non-trivial portion of the benchmarks includes very large specifications, with $>2^{10}$ subspaces per function.

\paragraph{Omnipath Gene Regulation.}

Because the first benchmark dataset is based entirely on existing models, we also prepared a second dataset simulating usage on a fresh biological problem. Specifically, we consider the gene regulatory network available in the Omnipath\footnote{\url{https://omnipathdb.org/}} database together with the scRNA-seq atlas of mouse neural cortex development\footnote{\url{https://www.ncbi.nlm.nih.gov/geo/query/acc.cgi?acc=GSE153164}}. First, we filtered the Omnipath network to retain only genes with non-trivial activity in the original dataset and kept only the largest strongly connected component. This left 308 genes, with a maximum function in-degree of 76. We then stratified the individual cells into the seven most prominent cell types using the annotations provided by the dataset authors. Next, we used \tool{scBoolSeq}\footnote{\url{https://github.com/bnediction/scBoolSeq}} to discretize the expression of individual genes across cell type populations, obtaining $0$, $1$, or N/A (where N/A corresponds to an uncertain result, where the cell sub-population does not contain a clear majority of $0$ or $1$ values). Each discretized cell type profile represents a single trap space in the final specification, with N/A values encoded as unconstrained symbolic intervals. To simulate varying levels of partial observability, we randomly sub-sampled the discretized cell profiles, generating 16 variations for each decile between 10\% and 90\% data retention, resulting in 144 benchmarks. Notably, only approximately 40\% of these benchmarks are satisfiable, because the original discretization cannot be realized using this regulatory network. Consequently, only some of the sub-sampled discretizations are satisfiable.

\paragraph{Methodology.}

The benchmarks reported in the main text were performed on a 32-core AMD Threadripper 2990WX with 256GB of RAM. However, to avoid resource contention, we only run up to 18 benchmarks in parallel, in which case we did not observe any out of memory errors (we did not limit memory consumption per benchmark). The machine is running an up-to-date version \texttt{12.14} of \tool{Debian} \tool{Linux} and version \texttt{1.93.0} of \tool{rustc}. We use \tool{Aeon} (\texttt{1.3.3}) and \tool{Bonesis} (\texttt{0.6.9}) (which internally uses \tool{Clingo} \texttt{5.6.2}) that are available on PyPI. For the \tool{Z3} solver, we use version \texttt{4.16.0}. Notably, we do not change any internal parameters of the solver (beyond the variable bias heuristic already described). Consequently, in our configuration the solver results are deterministic for a given machine and version, but can vary between versions or operating systems. Similarly, to the best of our knowledge, both \tool{Aeon} and \tool{Bonesis} are deterministic in their default setting, with \tool{Bonesis} being dependent on the version of \tool{Clingo}, which is fixed in our experiments. For comparison between tools, we use the number of completed instances within a given timeout (10 minutes), and a PAR-2 score. PAR-2 score is the average runtime across benchmark, counting failures as 20 minutes ($2\times$ the timeout).

\paragraph{Tool correctness.}

Our implementation provides basic automated correctness tests of essential features. However, we also compare the output of tested tools across benchmarks. In the default benchmark configuration, the tools do not print the inferred model, only SAT/UNSAT to indicate the main result. As such, for each benchmark run, we also tested a configuration that actually prints the inferred Boolean network (we do not report runtimes for this configuration). This output was then tested using \tool{Aeon} to verify that it indeed satisfies the prescribed trap space specification. We did not find any correctness issues across our benchmark runs. The only (expected) problem was encountered when using \tool{Bonesis} with only four clauses, in which case the tool sometimes missed satisfiable benchmarks and was consequently excluded from evaluation. 

\paragraph{Reproducibility.}

We provide the source code of the SMT solver library used in our experiments, as well as all scripts and input data used to generate, run, and analyze the benchmarks; the complete reproducibility artefact is published on Zenodo~\citep{huvar2026artefact}. For the generation of benchmark instances, we use a fixed randomness seed. Due to their large file sizes, the artefact does not include all pre-computed benchmark instances or the files containing the expected tool outputs; these can be re-created using the provided code and input data. For the purposes of testing and evaluation, the artefact includes a reduced set of pre-computed benchmarks (approx. 400 instances instead of 4,000).

During preliminary testing, we observed that the performance of each tool was largely deterministic (accounting for standard run-to-run variance caused by the operating system, task scheduling, etc.). Consequently, given the large number of benchmarks, we compare runtimes based on a single execution rather than computing averages over multiple runs or performing more complex statistical tests.

\section{SMT Methods Comparison}
\label{app:methods}

To evaluate the different variants of the proposed algorithm, we compare them on both datasets with a timeout of 10 minutes. Note that this evaluation was performed on a different machine than the experiments reported in the main text (AMD EPYC 7713, 64 cores, 2TB of RAM, \tool{Red Hat Linux} \texttt{9.8}; all other versions and parameters should be the same), and consequently, the absolute numbers of computed instances are different. However, all experiments in this comparative analysis were performed in the same environment.

\medskip

Specifically, we tested the following algorithms:

\begin{description}
    \item[\tool{quantified}] A naive implementation of subspace function specifications with monotonicity using quantifiers.
	\item[\tool{quantified-biased}] A version of \tool{quantified} with a bias towards full intervals.
	\item[\tool{eager}] A version of the instantiation-based algorithm that always immediately introduces all lemmas.
	\item[\tool{eager-biased}] A version of \tool{eager} that applies a bias towards full intervals.
	\item[\tool{lazy}] An implementation of the standard lazy lemma creation approach.
	\item[\tool{lazy-deferred}] A variant of \tool{lazy} that defers the creation of consistency lemmas.
	\item[\tool{lazy-biased}] A variant of \tool{lazy} with a bias towards full intervals.
	\item[\tool{lazy-deferred-biased}] A variant of the \tool{lazy} that uses both optimizations: deferred consistency lemmas and a bias towards full intervals.
\end{description}

\paragraph{Discussion.}

\begin{figure}
	\centering
	\includegraphics[width=0.75\linewidth]{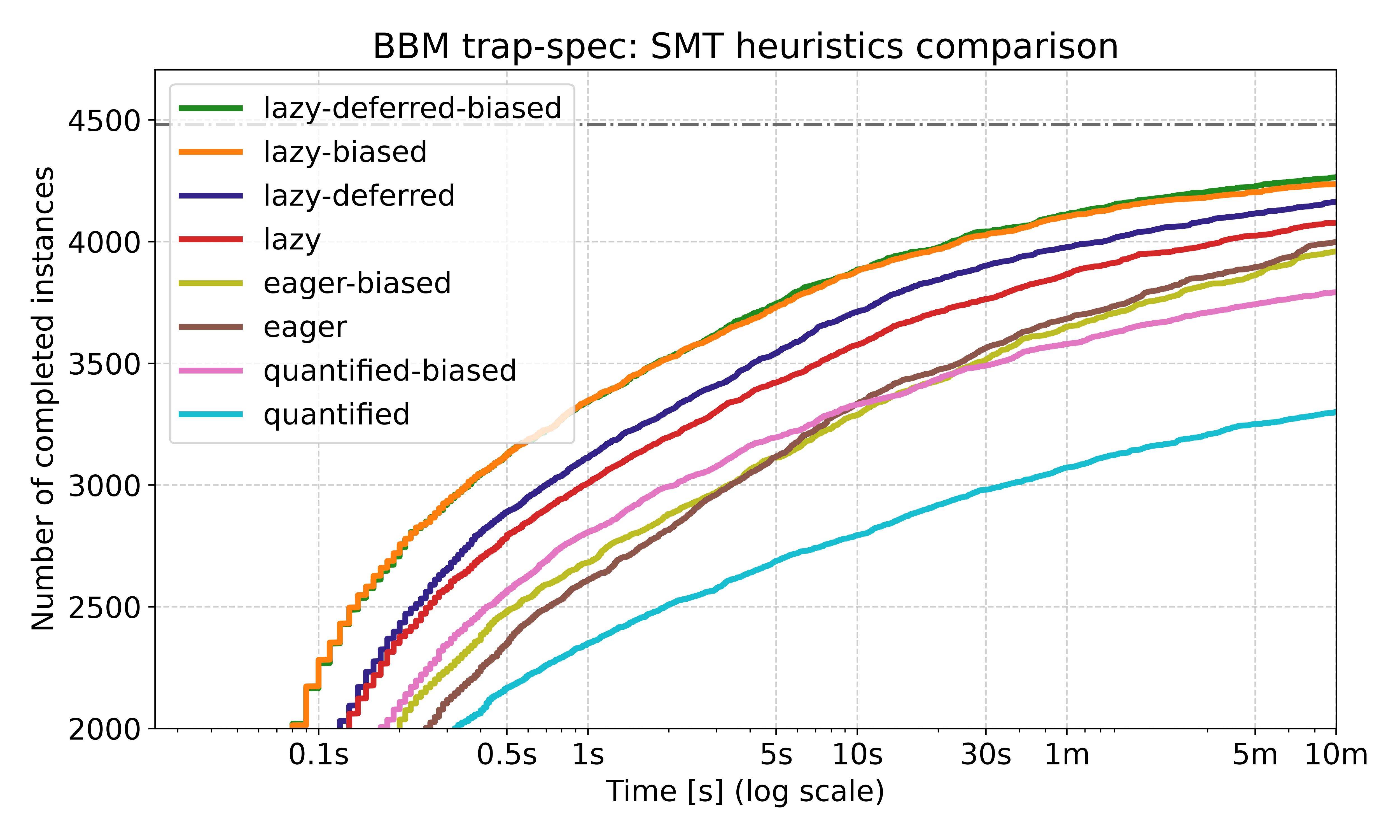}
	\caption{Comparison between individual variants of the SMT algorithm on the BBM dataset. The plot shows the number of successfully completed benchmark instances by each method (y-axis) before a specific time limit (x-axis). The time axis is logarithmic. Note that the number of completed instances starts at 2,000 to highlight differences between methods.}
	\label{fig:smt-methods-comparison-bbm}
\end{figure}

\begin{figure}
	\centering
	\includegraphics[width=0.75\linewidth]{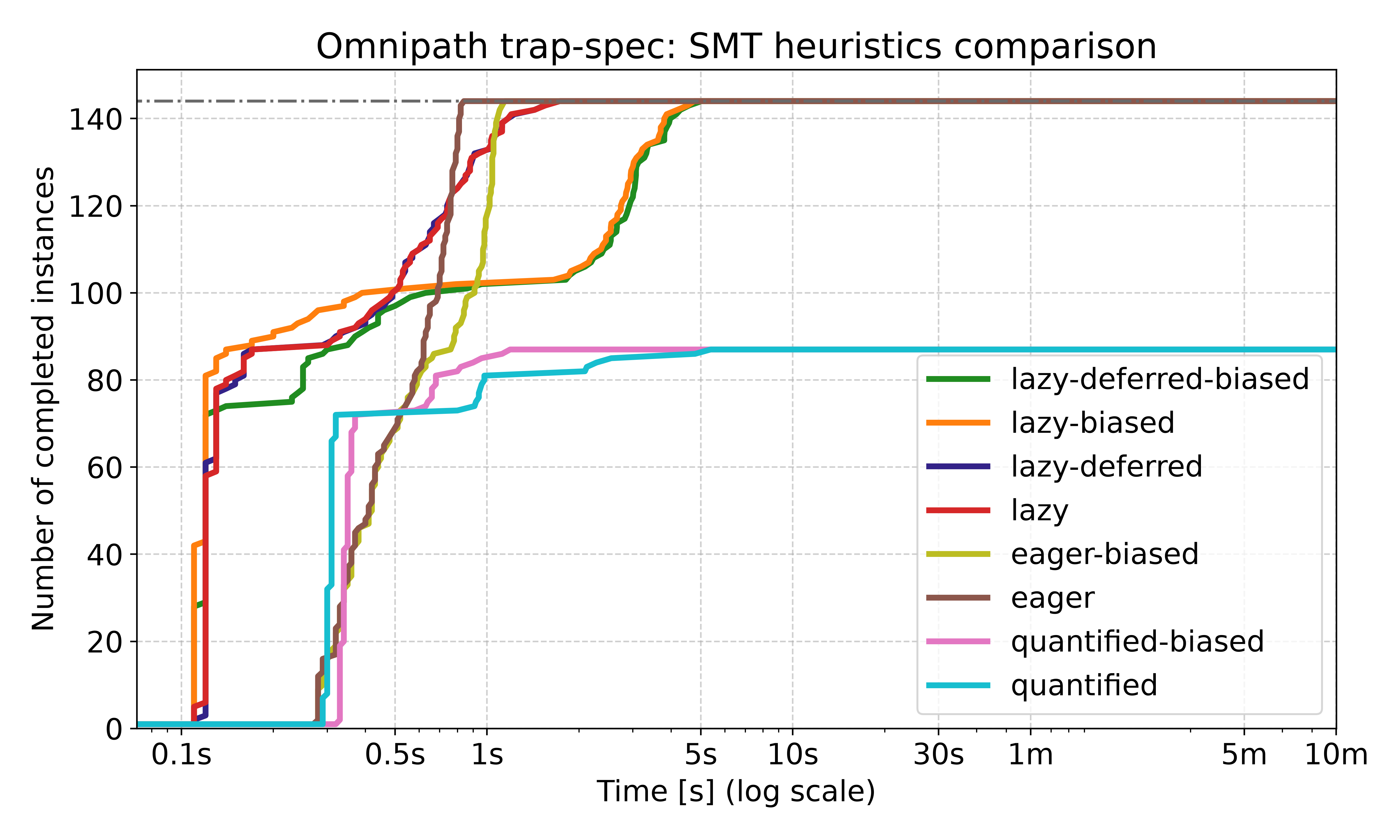}
	\caption{Comparison between individual variants of the SMT algorithm on the Omnipath dataset. The plot shows the number of successfully completed benchmark instances by each method (y-axis) before a specific time limit (x-axis). The time axis is logarithmic.}
	\label{fig:smt-methods-comparison-omnipath}
\end{figure}

The results of our experiments are presented in Figures~\ref{fig:smt-methods-comparison-bbm} and~\ref{fig:smt-methods-comparison-omnipath}, with absolute numbers and PAR-2 scores shown in Table~\ref{tbl:completed-benchmarks-heuristics}. First, it is clear that \tool{lazy-deferred-biased} completed the most benchmarks and was subsequently chosen for the evaluation reported in the main text. Furthermore, we observe that the \tool{$\star$-biased} algorithm variants generally perform better than their original counterparts, except for \tool{eager}, where the bias towards full intervals actually introduces a small performance regression. The biggest impact of the biased approach is seen with the \tool{quantified} algorithm. However, even with this improvement, it is still measurably slower than the \tool{eager} approach (and much slower than the best \tool{lazy} variant), and was not able to solve any SAT benchmark in the Omnipath dataset. We also note that extending \tool{lazy} with deferred consistency lemma creation measurably improves its performance but is ultimately superseded by the \tool{lazy-biased} variant. Nevertheless, the positive effect of the deferred optimization remains present even with full interval bias, albeit to a much smaller degree. Notably, on the Omnipath instances, the \tool{eager} approach slightly outperforms most \tool{$\star$-biased} and \tool{lazy-$\star$} variants, meaning for \emph{small specifications on complex graphs}, it may be beneficial to skip the lazy instantiation or advanced heuristics. However, do note that all runs still finish within 5s.

\begin{table}	
	\centering
	\setlength\tabcolsep{4 pt}
	\begin{tabular} { L{124pt} R{64pt} R{44pt} R{64pt} R{80pt} R{44pt} }
        \toprule
		{} & \multicolumn{2}{c}{\textsc{BBM}} & \multicolumn{3}{c}{\textsc{Omnipath}} \\
        \midrule
		{Total instances} & \multicolumn{2}{c}{4482} & 57 & 87 &\\
        & Solved (SAT) & PAR-2 & Solved (SAT) & Solved (UNSAT) & PAR-2 \\
        \midrule
		\tool{quantified} & 3300 & 329s & 0 & 87 & 475s \\
        \tool{quantified-biased} & 3792 & 196s & 0 & 87 & 475s \\
        \tool{eager} & 3998 & 148s & 57 & 87 & $\sim$ $0.53$s \\
        \tool{eager-biased} & 3960 & 158s & 57 & 87 & $\sim$ $0.63$s \\
        \tool{lazy} & 4077 & 120s & 57 & 87 & $\sim$ $0.36$s\\
        \tool{lazy-deferred} & 4163 & 96s & 57 & 87 & $\sim$ $0.36$s\\
        \tool{lazy-biased} & 4237 & 73s & 57 & 87 & $\sim$ $0.96$s\\
        \tool{lazy-deferred-biased} & 4265 & 67s & 57 & 87 & $\sim$ $1.03$s \\
        \bottomrule
	\end{tabular}
    \caption{The number of successfully solved benchmark instances across the tested optimization heuristics and the respective PAR-2 score (penalized average runtime with a 10-minute timeout). Omnipath dataset is stratified into SAT and UNSAT benchmarks.}	
    \label{tbl:completed-benchmarks-heuristics}
\end{table}

\end{document}